# MovingShip: An event-level underwater acoustic dataset of vessel passages with linked trajectories

Chen Ling[1†], Shuqing Ma[1†], Qiang Lan[1*], Lilun Zhang[1], Qi Zhang[2]

[1] College of Meteorology and Oceanography, National University of Defense Technology, Changsha, China

[2] GEOMAR Helmholtz Centre for Ocean Research Kiel, Kiel, Germany

† These authors contributed equally to this work.

* Corresponding author. *E-mail address: lanqiang@nudt.edu.cn* (Q. Lan).

## Abstract

Vessels are a major source of anthropogenic underwater sound, yet few event-level datasets provide continuous acoustic recordings of vessel passages with corresponding vessel tracks. MovingShip combines long-term underwater acoustic recordings from two fixed Ocean Networks Canada hydrophone sites in the Strait of Georgia, Canada, with concurrent Automatic Identification System (AIS) records. Dataset construction involved AIS track reconstruction, closest point of approach (CPA) estimation, concurrent audio extraction, and quality control of track continuity, acoustic event boundaries, and interference from nearby vessels. The dataset comprises 8,759 events from 2,240 unique vessels across 19 identified vessel types, totaling approximately 2,023 h of audio (statistics are preliminary pending completion of quality control). Each event includes a lossless FLAC audio recording, a reconstructed continuous vessel track, event metadata, source data provenance, and a quicklook. By capturing acoustic variations throughout vessel approach, CPA, and departure, MovingShip supports the analysis of received acoustic signals in relation to vessel motion, passive acoustic vessel detection and classification, and the development and evaluation of machine learning methods.

# 1. Background & Summary

The marine acoustic environment is shaped by geophysical, biological, and anthropogenic sound sources. Commercial shipping and other vessel activity are major sources of low-frequency anthropogenic underwater sound[1,2]. Vessel propulsion systems, propeller cavitation, and onboard machinery generate underwater radiated noise across a broad frequency range. The low-frequency components can propagate over long distances and influence marine soundscapes in coastal and offshore waters[3,4]. Vessel acoustic signals are important for marine soundscape characterization and environmental noise assessment. They also provide the primary information for passive acoustic vessel detection, identification, and classification[5,6]. Data-driven methods, including machine learning and deep learning, are increasingly used in marine acoustics research[7]. Field recordings with reliable vessel annotations, explicit spatiotemporal information, and systematic quality control are essential for acoustic monitoring, vessel activity analysis, and data-driven modeling[8,9].

Publicly available underwater acoustic datasets of vessels have expanded in size, annotation detail, and scope of application. Early datasets primarily focused on vessel acoustic characteristics and vessel-type classification. ShipsEar[10] provides 90 recordings totaling approximately 3 h and covering 11 vessel types. DeepShip[11] increases the scale to approximately 47 h of acoustic recordings from 265 vessels of four types. Oceanship[12] incorporates Automatic Identification System (AIS) records and provides approximately 121 h of underwater audio covering 15 vessel types, with position and speed information for some vessels. More recent datasets address large-scale acoustic recognition, multi-scenario monitoring, and environmental noise assessment. ONCship[13] comprises approximately 4,521 h of underwater audio organized into 10 s clips for acoustic representation learning, vessel-type classification, and individual vessel identification. PORTIA[14] combines port hydrophone recordings and concurrent AIS records to generate short audio clips for vessel detection, vessel-type classification, and multi-vessel monitoring. DeuteroNoise[15] provides approximately 690 h of continuous, calibrated underwater recordings from three

European marine regions, accompanied by AIS-linked vessel passage annotations for research on vessel noise and marine soundscapes.

The acoustic signals recorded during a vessel passage are influenced by the source characteristics of the vessel, the underwater propagation environment, and acoustic reception conditions. Vessel type, hull dimensions, propulsion state, and speed influence underwater radiated noise[16]. The sound-speed structure of the water column, water depth, seabed properties, and sea state affect propagation, while the hydrophone’s frequency response and deployment depth affect the received signal[17,18]. As a vessel moves, its distance and bearing relative to the hydrophone change continuously, altering the acoustic propagation conditions. The spectral characteristics and power of the received signal consequently vary over time[19]. Passive acoustic detection, identification, localization, and tracking of moving vessels are fundamental problems in underwater acoustic signal processing. Analysis of acoustic variations throughout a vessel passage requires continuous acoustic recordings and corresponding information on vessel motion and position relative to the hydrophone.

Existing AIS-linked datasets use AIS records to annotate vessel attributes, associate acoustic recordings with vessels, and identify passage events. Data organization varies according to the intended applications. Short audio clips are suitable for vessel detection and classification, while continuous recordings and event annotations support marine soundscape analysis and vessel noise assessment. Event-level analysis of individual vessel passages requires continuous acoustic recordings linked to concurrent vessel tracks. Such paired records preserve the temporal evolution of acoustic characteristics and their spatial relationship to vessel motion throughout approach and departure. However, few publicly available datasets adopt the complete vessel passage as the basic data unit and systematically associate acoustic recordings with target vessel tracks. AIS records support track reconstruction, identification of the closest point of approach (CPA), and spatiotemporal alignment of acoustic recordings with vessel motion[20]. AIS reporting intervals, track continuity, and the completeness of vessel attributes can vary considerably. Acoustic recordings may also contain interference from nearby vessels and other sound sources. Reliable event-level data therefore require systematic quality control of vessel tracks, acoustic event boundaries, and interference from other vessels[21,22].

MovingShip is based on long-term observations from the ocean observing network operated by Ocean Networks Canada (ONC) off the coast of British Columbia, Canada. Continuous hydrophone recordings and concurrent AIS records from ONC provide the basis for identifying and analyzing vessel passage events[23]. The dataset covers two fixed hydrophone sites: Strait of Georgia Central (SCVIP) and Strait of Georgia East (ECHO3.H1). Track reconstruction, CPA estimation, acoustic event extraction, and manual quality control have yielded 8,759 events totaling approximately 2,023 h of audio (quality control pending at ECHO3.H1). MovingShip adopts individual vessel passages as the basic data unit. Each event includes a lossless audio recording, a reconstructed continuous vessel track, event-level metadata, source data provenance, and a quicklook for browsing and quality assessment. By preserving the temporal correspondence between acoustic recordings and vessel tracks throughout approach, closest passage, and departure, the dataset enables analyses of acoustic variations in relation to vessel motion and observation geometry. Users can select analysis windows and calculate acoustic features according to their research objectives. The dataset also supports passive acoustic vessel detection, classification, localization, and tracking, as well as machine learning model development and evaluation of generalization to unseen vessels.

# 2. Methods

## 2.1. Data sources

AIS and underwater acoustic data were obtained from the Ocean Networks Canada (ONC) Oceans 3.0 data platform[23]. Site selection was based on the temporal overlap between AIS and acoustic records, hydrophone deployment conditions, and the frequency and trajectory characteristics of close-range vessel passages. Version 1.0 of the dataset covers two fixed hydrophone sites: Strait of Georgia Central (SCVIP)[24] and Strait of Georgia East (ECHO3.H1)[25]. Both sites are located in a major shipping area of the Strait of Georgia (Fig. 1), with hydrophones deployed near the seabed in open waters approximately 10 km from the nearest shore. Vessel tracks near these sites generally show clear approach, closest passage, and departure phases, facilitating the identification of individual passages with less interference from complex vessel movements typically encountered in ports and nearshore waters. Table 1 summarizes the site coordinates, water depths, and acoustic observation periods.

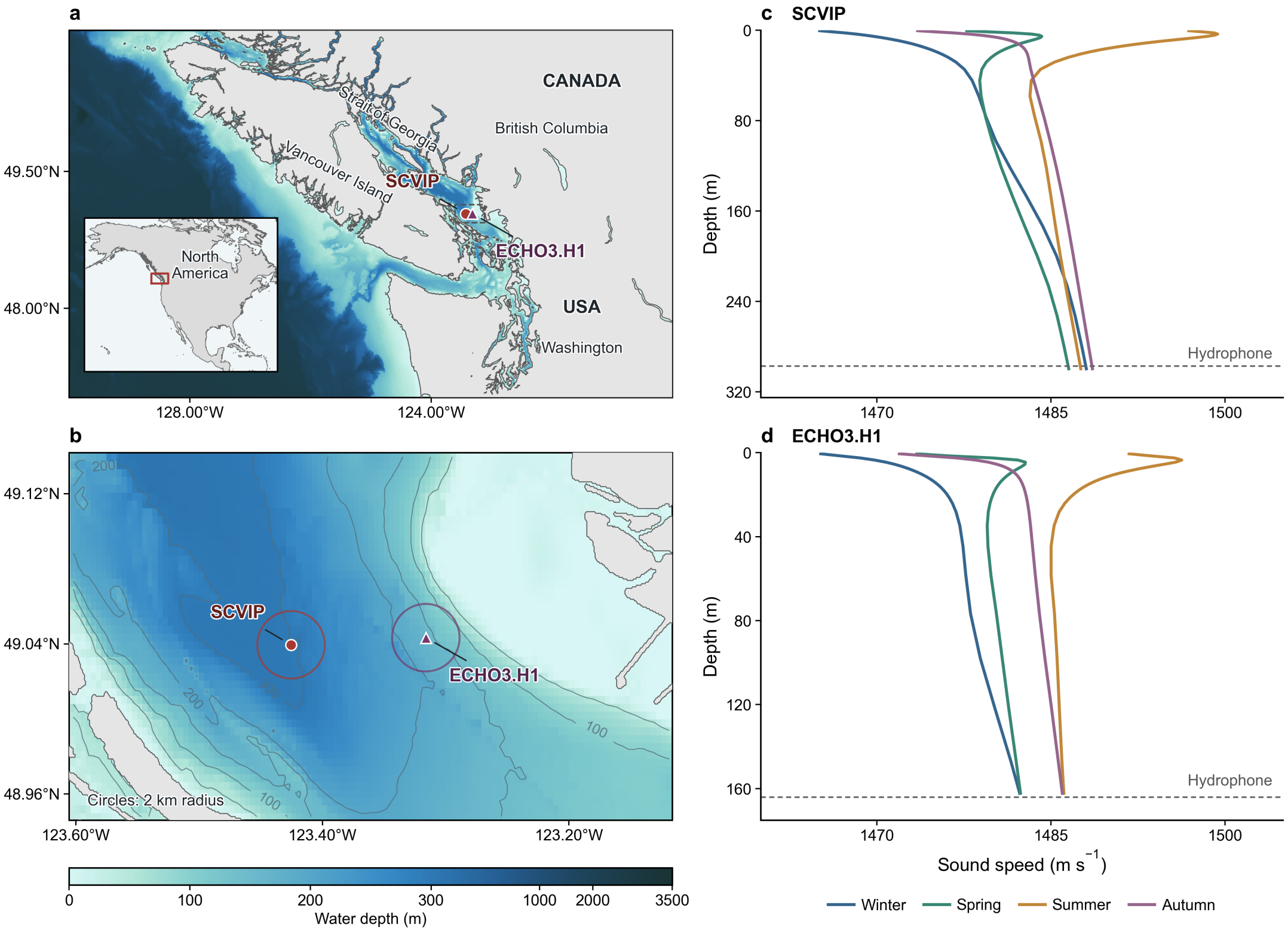

**Figure 1.** Study area, hydrophone sites, and seasonal sound-speed profiles. (a) Locations of the SCVIP and ECHO3.H1 hydrophone sites in the Strait of Georgia. (b) Local bathymetry and 2 km radius circles centered on each hydrophone. (c–d) Seasonal sound-speed profiles at SCVIP and ECHO3.H1, respectively. Bathymetry is from GEBCO 2025[26]. Sound speeds were calculated from monthly mean temperature and salinity fields from SalishSeaCast v21-11[27,28] for 2007–2025 using the TEOS-10 Gibbs SeaWater (GSW) Oceanographic Toolbox[29,30]. Dashed horizontal lines mark the hydrophone deployment depths.

| **Parameter** | **Strait of Georgia Central** | **Strait of Georgia East** |
| --- | --- | --- |
| Site code | SCVIP | ECHO3.H1 |
| Latitude | 49.039524° N | 49.043300° N |
| Longitude | 123.425438° W | 123.316108° W |
| Water depth | 297 m | 164 m |
| Observation period | 5 Mar 2020–15 Aug 2021, 11 Mar 2022–30 Aug 2022 | 4 Mar 2020–30 Apr 2021 |
| Hydrophone position | Near seabed | Near seabed |
| Hydrophone model | Ocean Sonics icListen AF | JASCO M36-V35-100 |
| Sampling rate | 32 kHz | 128 kHz |

**Table 1.** Hydrophone sites and acoustic recording characteristics of the MovingShip dataset.

AIS records collected during the hydrophone observation periods provide information on vessel motion and attributes[31]. Dynamic AIS messages provide vessel position, speed over ground (SOG), and course over ground (COG). Static AIS messages provide vessel attributes such as the Maritime Mobile Service Identity (MMSI) and vessel type. These records support vessel track reconstruction, passage event detection, CPA estimation, and vessel attribute annotation.

AIS and acoustic records were temporally aligned using Coordinated Universal Time (UTC). The same event extraction and quality control procedures were adopted at both sites (Fig. 2). Raw AIS records were checked, and vessel tracks were reconstructed to identify close vessel passages and determine their CPA times and core windows. Each selected track was then associated with concurrent hydrophone recordings, and preliminary acoustic event boundaries were estimated from variations in band-power levels. Finally, track continuity, event boundaries, and interference from nearby vessels were manually assessed using the MovingShip quality control software to determine which events to retain and finalize their audio boundaries.

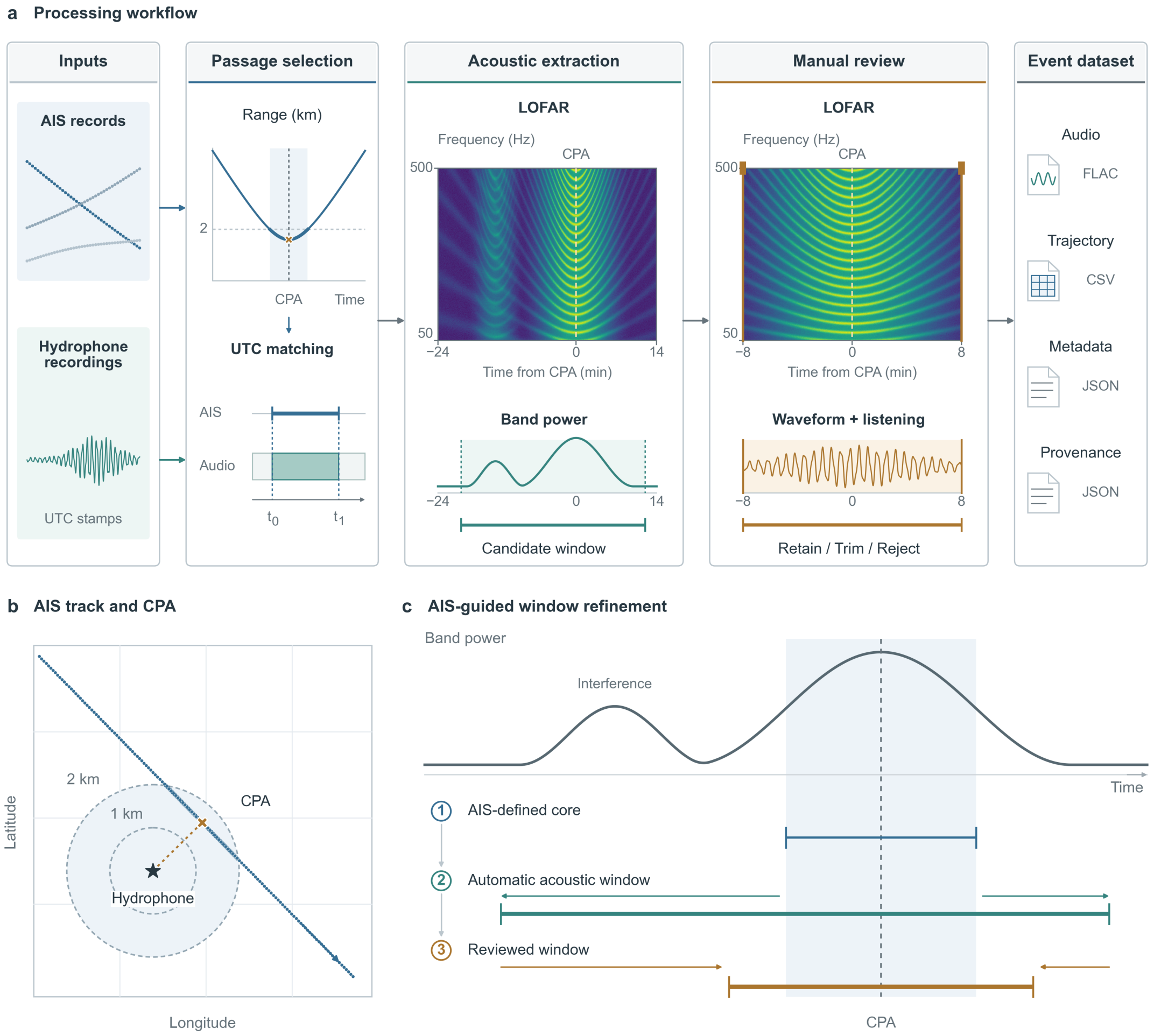

**Figure 2.** Workflow for constructing the MovingShip dataset. (a) Processing steps from AIS and hydrophone records to the final dataset. (b) Vessel track and CPA relative to the hydrophone. (c) Automated boundary detection and manual refinement of the acoustic event window, showing the AIS-defined core window, the automatically determined acoustic window, and the final event window.

## 2.2. Vessel passage identification

Raw AIS messages were checked for completeness, and multipart messages were reassembled. AIS position records associated with each MMSI were sorted chronologically, and continuous vessel tracks were reconstructed by linking successive positions within an allowable time gap[32]. The horizontal distance from each AIS position to the hydrophone was then calculated using

$$d_i = 2R\arcsin[\sqrt{\sin^2(\frac{\phi_i - \phi_h}{2}) + \cos\phi_i \cos\phi_h \sin^2(\frac{\lambda_i - \lambda_h}{2})}], \tag{1}$$

where $(\phi_i, \lambda_i)$ and $(\phi_h, \lambda_h)$ are the latitude and longitude of the vessel and hydrophone, respectively, expressed in radians. The mean Earth radius, $R$, is 6,371 km. AIS positions satisfying $d_i < 2\ \text{km}$ were classified as close-range observations and grouped into initial candidate segments based on temporal and track continuity. Segment boundaries were defined where the time interval between successive observations exceeded 600 s or where clear discontinuities occurred in the original tracks. Continuity between adjacent segments of the same vessel was further assessed using course and speed information. The difference in COG between adjacent segments was required to be <35°, and the speed estimated from displacement and elapsed time was required to be physically plausible and consistent with the AIS-reported SOG. Adjacent segments meeting these criteria were merged into a single event. Distinct passages by the same vessel, occurring at different times or involving separate movements such as course reversals, were treated as independent events.

The CPA of each vessel passage was determined from the reconstructed continuous track. To obtain a continuous representation of vessel positions, AIS-reported latitude and longitude were linearly interpolated in time[33] using

$$\mathbf{p}(t) = \mathbf{p}_i + \frac{t - t_i}{t_{i+1} - t_i}\left(\mathbf{p}_{i+1} - \mathbf{p}_i\right), \qquad t_i \le t \le t_{i+1} \tag{2}$$

where $\mathbf{p}_i = (\phi_i, \lambda_i)$ denotes the AIS position vector for observation $i$. The interpolated positions from Eq. (2) were substituted into Eq. (1) to determine the CPA distance $d_{\text{CPA}}$ and the corresponding CPA time $t_{\text{CPA}}$. Vessel motion before and after the CPA was examined to identify passages with clear approach and departure phases. Eligible passages were required to exhibit a generally decreasing vessel-to-hydrophone distance during approach and an increasing distance during departure, with a median SOG of at least 1 knot to exclude vessels lingering near the hydrophone at low speeds. For passages meeting these criteria, the time interval during which the vessel was within 2 km of the hydrophone was defined as the core window for matching acoustic recordings.

## 2.3. Event audio extraction

The AIS-defined core window was used to retrieve concurrent hydrophone recordings. ONC stores raw acoustic recordings in 300 s segments, and individual vessel passages typically span multiple files. Adjacent files were therefore concatenated in chronological order, and the initial analysis window was defined by extending the core window by 300 s on either side. Vessel type, speed, and CPA distance influence the strength and duration of the received acoustic signals, resulting in variations across passage events[34]. Acoustic event boundaries were thus identified based on variations in received band power relative to the local acoustic background.

To analyze the time-frequency structure of the acoustic signal, audio sample amplitudes were expressed relative to digital full scale, and the signal was divided into 1 s frames with 50% overlap. The DC component was removed from each frame before applying a Hann window[35]. The one-sided power spectral density (PSD) of each frame was then calculated from the discrete Fourier transform using

$$S_m(f_k) = \frac{2}{f_s \sum_{n=0}^{N-1} w^2[n]} \left| \sum_{n=0}^{N-1} \left( x_m[n] - \overline{x}_m \right) w[n] \exp\left( -\mathrm{i} \frac{2\pi kn}{N} \right) \right|^2, \tag{3}$$

where $x_m[n]$ is the $n$th normalized audio sample in the $m$th analysis frame. Each frame contains $N$ samples and spans 1 s. The term $w[n]$ is the Hann window, which has the same length as the analysis frame, $f_s$ is the sampling rate, and $f_k = k f_s / N$ is the $k$th discrete frequency. The spectral analysis was restricted to the 50–500 Hz frequency band, with a frequency spacing of 1 Hz and a frame step of 0.5 s. For the $m$th frame, the band-power level $L_m$, expressed in decibels relative to digital full scale (dBFS), was calculated by integrating the power spectral density over this frequency band on a linear scale and converting the resulting power to decibels using

$$L_m = 10\log_{10}\left[\sum_{50 \le f_k \le 500} S_m(f_k)\Delta f\right], \tag{4}$$

where $\Delta f = 1\,\mathrm{Hz}$ is the frequency spacing. Band power was also calculated for the 50–150, 150–300, and 300–500 Hz subbands to characterize frequency-dependent variations in acoustic energy. To reduce the influence of short-term fluctuations on boundary detection, band-power levels were aggregated into non-overlapping 10 s bins using the median and subsequently smoothed with a three-point running median filter. The target peak was identified within the core window, with the search restricted to ±180 s around the CPA time. The local background level was estimated as the 20th percentile of the smoothed band-power levels within the current analysis window. Only candidate events with a target peak level at least 3 dB above the estimated background level were retained[36].

Event boundaries were searched for on both sides of the core window. A boundary was identified by either a local minimum at least 3 dB below the target peak or a period of low band power lasting at least 30 s. If a qualifying boundary was not found on one side of the initial analysis window, the window was extended on that side in 300 s increments, with the background level re-estimated and local minima identified at each step. The extension was limited to 1,800 s beyond each edge of the core window, and the total analysis window was limited to 7,200 s. To avoid prematurely excluding potentially usable passages, candidate events with unresolved boundaries or multiple peaks associated with nearby vessel interference were retained for manual quality control, during which vessel interference was assessed and the final audio boundaries were determined.

## 2.4. Quality control

We developed MovingShip QC, an interactive application for reviewing automatically extracted candidate events (Fig. 3). The application displays the audio waveform, low-frequency analysis and recording (LOFAR) spectrogram, band-power levels, and vessel-to-hydrophone distance along a common time axis, together with the synchronized AIS track. The interface marks the target vessel’s CPA, the AIS-defined core window, and both automatically proposed and manually selected event boundaries. Reviewers can examine acoustic variations in relation to vessel motion, listen to the audio, and adjust the event boundaries interactively. Quality control combines automated boundary suggestions with manual assessment, focusing on interference from nearby vessels and the determination of final acoustic event boundaries.

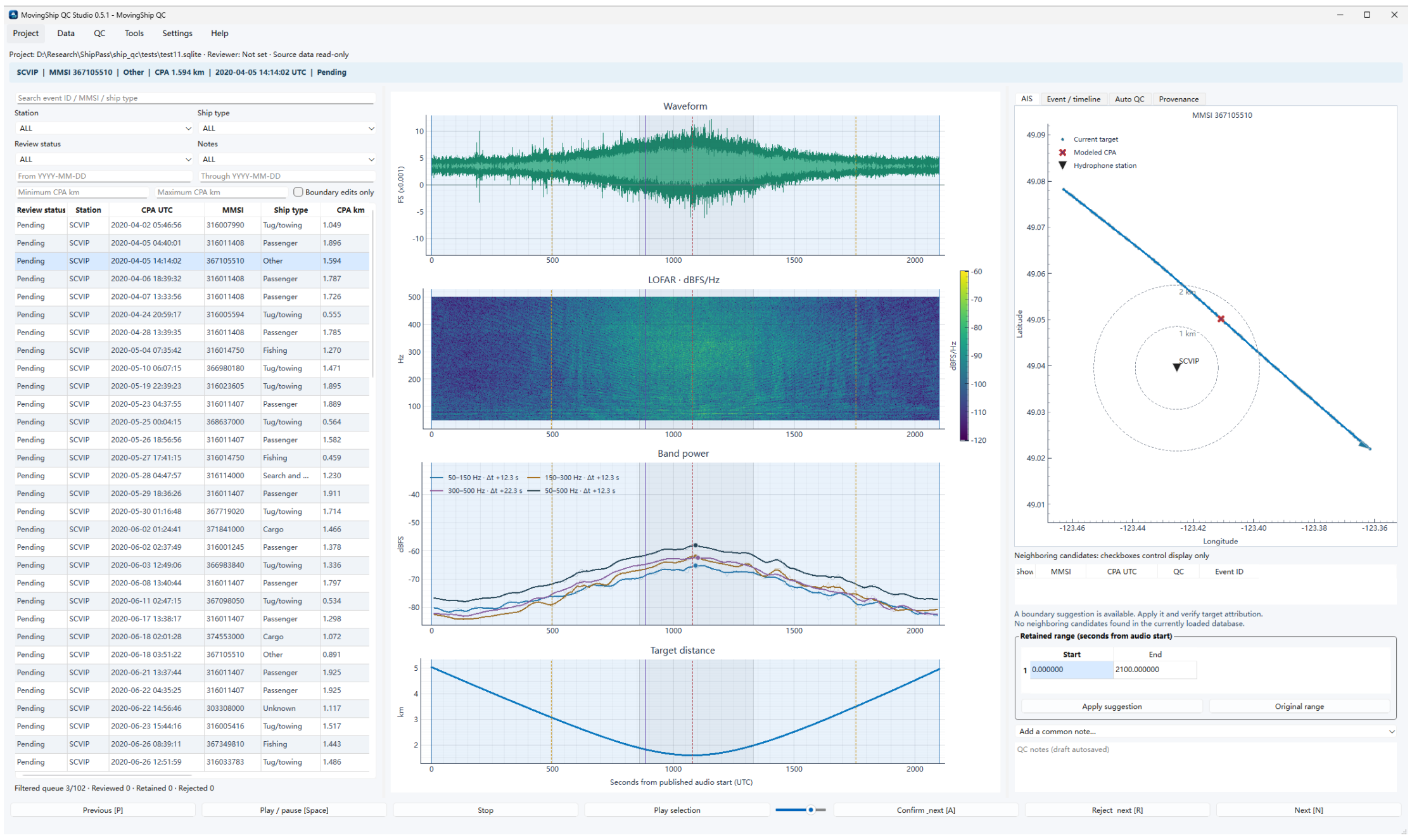

**Figure 3.** Interface of the MovingShip dataset quality control software.

The initial extraction described in Section 2.3 was designed to retain as many candidate events as possible. During quality control, MovingShip QC applies more stringent boundary detection criteria to limit the inclusion of adjacent acoustic activity. The target peak is identified near the CPA, and the local background level is estimated as the 20th percentile of band-power levels within the contiguous interval of valid data containing the peak. The boundary detection threshold is defined as the background level plus 25% of the difference between the target peak and background levels, with all levels expressed in dBFS. The software searches outward from the target peak in both temporal directions to identify points where the band-power level falls to this threshold. Unlike those obtained during initial extraction, the suggested boundaries may fall within the 2 km core window. When multiple local peaks are present, the intervening minima are used to further constrain the suggested boundaries.

Additional peaks are flagged as potential interference from nearby vessels if they have a prominence of at least 4 dB, a width of at least 20 s, and a temporal separation of at least 60 s from the target peak. The minimum between the two peaks must also be at least 4 dB below the lower peak. For each additional peak, the software searches for candidate passages at the same site with available AIS tracks and CPA times within ±90 s of the peak. The matched AIS tracks assist reviewers in identifying potential sources of interference and assessing their extent. Final decisions on event retention and audio boundaries are made by the reviewers.

Reviewers examined the target vessel’s AIS track alongside the LOFAR spectrogram and band-power levels and listened to the corresponding audio recording to assess whether the acoustic response was consistent with vessel motion and whether interference from nearby vessels or other sources was present. Events were excluded if overlapping signals obscured the main acoustic response of the target vessel or prevented reliable identification of event boundaries. When the target response remained identifiable, the automatically suggested boundaries served as a guide for manual review, with particular attention to the continuity of persistent spectral features and the presence of prominent transients. The suggested boundaries were either retained or adjusted to trim the recording at points of decreasing band power or identifiable minima between peaks. At most one continuous audio interval was retained for each candidate event. The final boundaries could lie within the AIS-defined core window, but the retained interval was required to include the target vessel’s CPA time.

Events that passed quality control were included in the final dataset. For each retained event, the audio was saved in lossless FLAC format, and the target vessel track was reconstructed at 1 s intervals relative to the audio start time. Vessel positions within the AIS observation period were reconstructed by piecewise linear interpolation of latitude and longitude, while positions beyond this period were extrapolated using the speed and course at the corresponding endpoint. The reconstructed track also retains the timestamps of the original AIS observations and the exact audio boundaries. Event metadata document the track reconstruction details and associated quality flags, while provenance records link each event to its source data.

# 3. Data Records

A preview subset of MovingShip[37] containing 10 quality-controlled vessel passage events from SCVIP is available on Zenodo at https://doi.org/10.5281/zenodo.24652482. The complete dataset will be made publicly available upon publication of the peer-reviewed article. The dataset is organized by vessel passage event, linking audio, AIS tracks, and descriptive information (Fig. 4). The archive contains a README file and three directories: metadata, events, and quicklooks. Version 1.0 covers two sites. SCVIP comprises 1,227 quality-controlled events totaling 447 h of audio, while ECHO3.H1 comprises 7,532 candidate events totaling 1,576 h of audio (quality control pending).

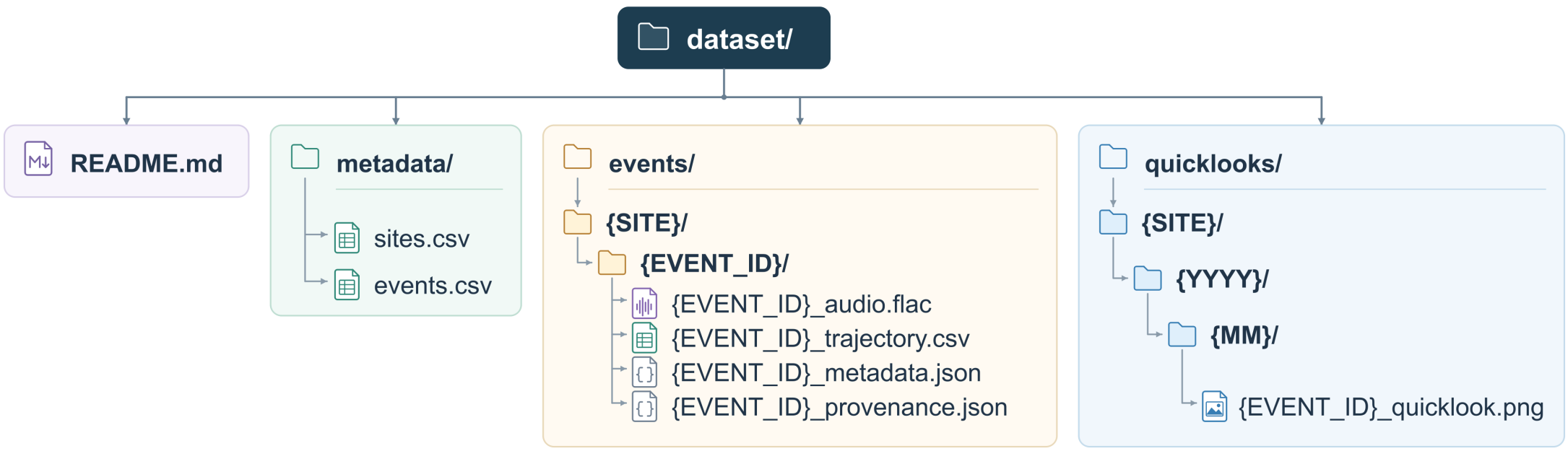

**Figure 4.** Directory and file structure of the MovingShip dataset.

## 3.1. Metadata directory

Metadata are provided in two CSV files: a site information table (sites.csv) and an event index (events.csv). The site information table contains the site code and name, geographic coordinates (latitude and longitude), deployment and hydrophone device identifiers, and deployment start and end times. The event index contains one row per event and provides the information needed to filter events and locate the corresponding data files. The recorded fields include the event identifier, site code, MMSI, vessel type and its corresponding code, CPA time and position, vessel-to-hydrophone horizontal distance and vessel speed at CPA, and the start time, end time, and duration of the audio recording.

## 3.2. Event data directory

Event data are organized by site and event identifier under events/<SITE>/<EVENT_ID>/. The event identifier combines the site code, CPA time, and MMSI of the target vessel. Each event directory contains four files: an audio recording, a reconstructed vessel track, event metadata, and a provenance record (Table 2).

| File suffix | Format | Description |
| --- | --- | --- |
| _audio | FLAC | Digital audio waveform of the vessel passage |
| _trajectory | CSV | Target vessel track reconstructed at 1 s resolution, with timestamps, latitude, longitude, horizontal distance to the hydrophone, and speed over ground |
| _metadata | JSON | Event details, including vessel attributes, CPA parameters, audio time bounds, sampling parameters, quality control information, and track reconstruction details |
| _provenance | JSON | Source AIS and audio files used for the event |

**Table 2.** Data files for each vessel passage event.

The audio file contains the digital waveform recorded during the vessel passage. Instruments and recording settings may vary across sites and deployments, with the corresponding details documented in the event metadata. The trajectory file provides a continuous track of the target vessel over the audio interval, reconstructed at 1 s intervals from discrete AIS observations. The synchronized trajectory allows users to examine acoustic variations in relation to vessel motion. The provenance file links each event to its original AIS records and audio files, facilitating data traceability, verification, and reproducibility[38].

## 3.3. Event quicklooks

Event quicklooks are provided as PNG files organized by site, year, and month. Each quicklook is named using its event_id and can be linked to the corresponding event files through the event index. The quicklook provides an integrated view of vessel motion and acoustic characteristics throughout the passage (Fig. 5), including the waveform envelope, the 50–500 Hz LOFAR spectrogram, band-power time series in four frequency bands (50–150, 150–300, 300–500, and 50–500 Hz), and the temporal evolution of the horizontal vessel-to-hydrophone distance. The band-power peak in each frequency band and its time offset from CPA ($\Delta t$) are marked. A trajectory map displays the AIS track, hydrophone location, CPA location, and reference distances. The quicklooks facilitate event browsing, screening, and rapid quality assessment. For quantitative analyses, users can access the lossless audio and reconstructed vessel track in the corresponding event directory.

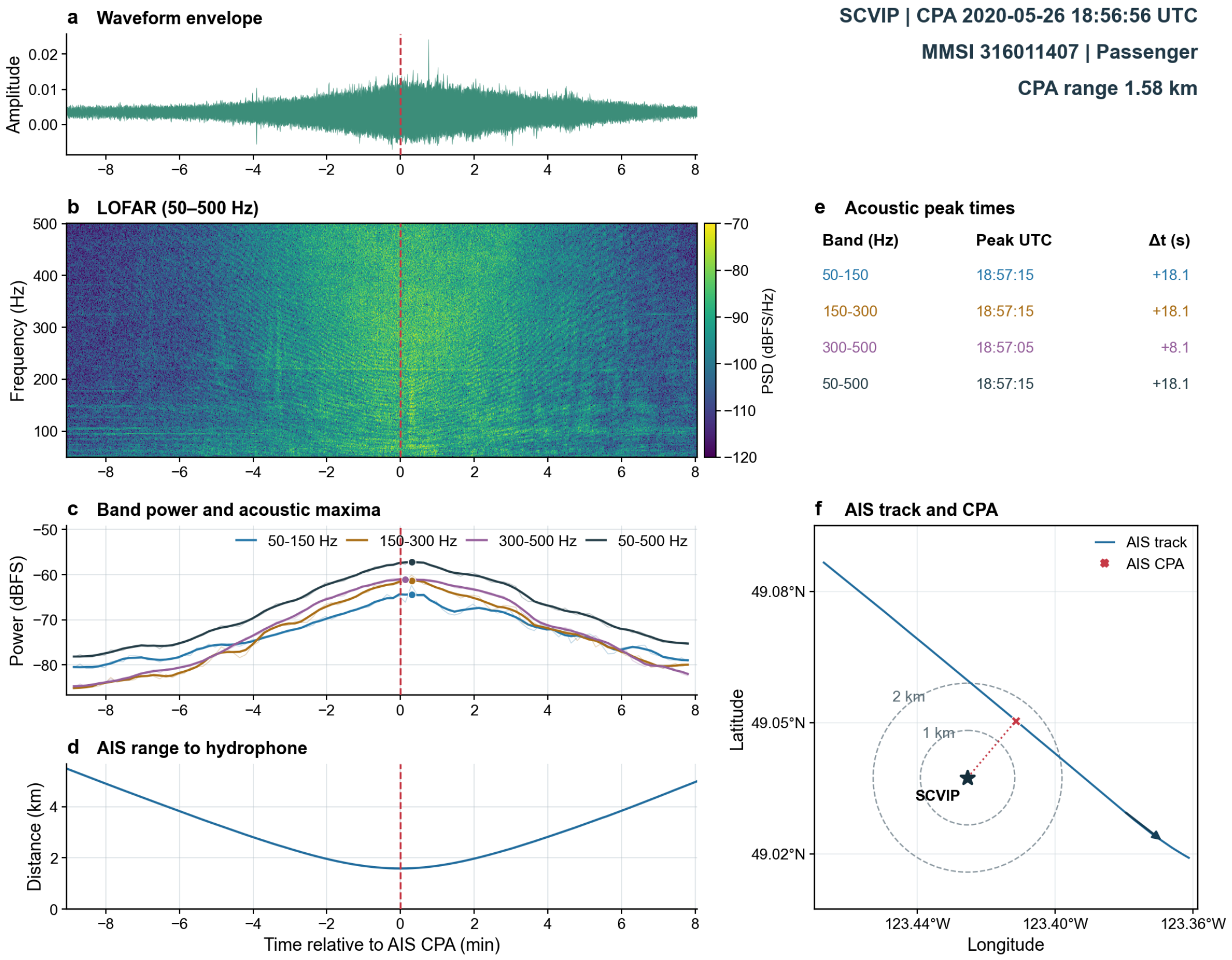

**Figure 5.** Example quicklook for a vessel passage event. (a) Waveform envelope. (b) 50–500 Hz LOFAR spectrogram. (c) Band-power time series and peaks in four

frequency bands. (d) AIS-derived horizontal distance between the vessel and the hydrophone. (e) Band-power peak times and their offsets from CPA. (f) AIS track and CPA location. The red dashed lines in (a–d) mark the AIS-derived CPA time.

## 4. Data Overview

Figures 6 and 7 summarize the number and proportion of events, the number of unique vessels, and the total audio duration by AIS-reported vessel type at each site. Each vessel passage is treated as a separate event, allowing multiple events to originate from the same vessel. Unique vessels are distinguished by their MMSIs, and their counts provide a measure of vessel diversity, which is particularly relevant to vessel-independent data partitioning and the evaluation of model generalization to unseen vessels[39]. At SCVIP, the 1,227 events represent 318 unique vessels across 15 identified vessel types. At ECHO3.H1, the 7,532 events represent 2,131 unique vessels across 19 identified vessel types (quality control pending). Events without AIS-reported vessel type information are assigned to the Unknown category. All reported statistics can be reproduced from the event-level records in metadata/events.csv.

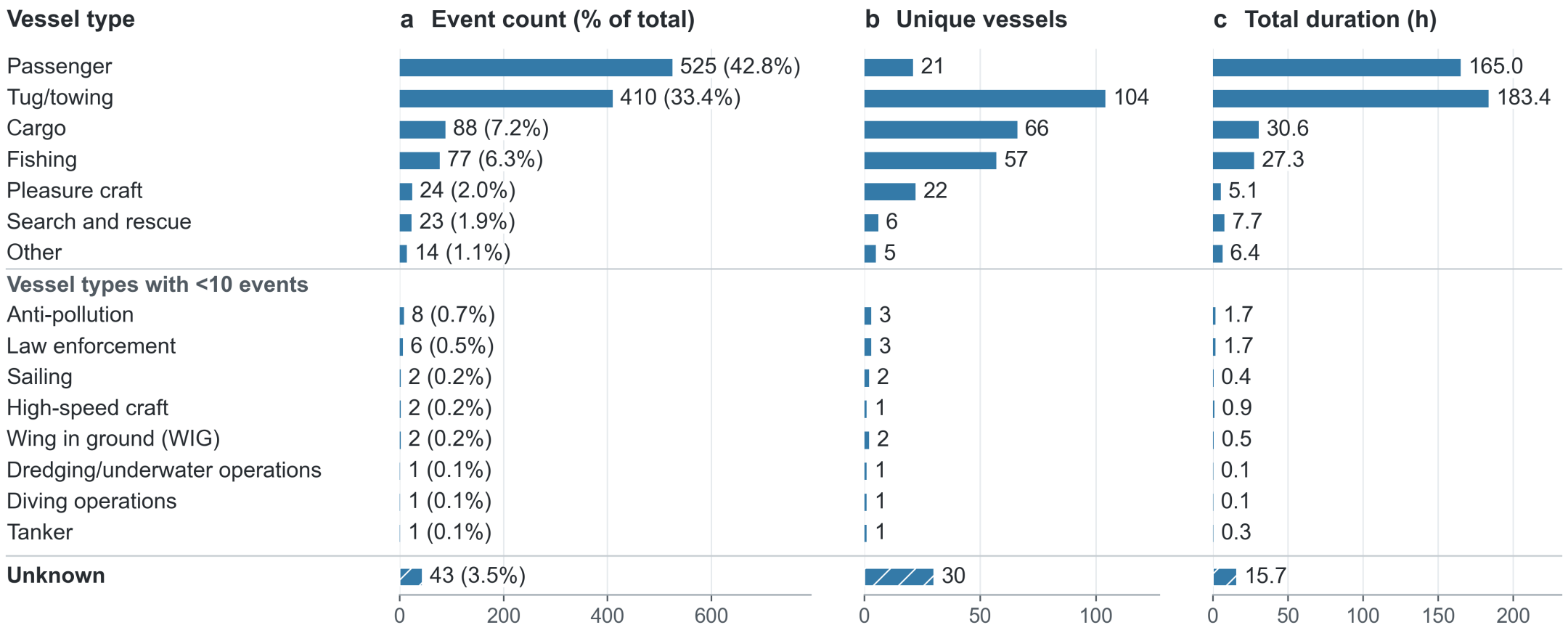

**Figure 6.** Dataset statistics by vessel type at SCVIP. (a) Number and proportion of vessel passage events. (b) Number of unique vessels. (c) Total audio duration.

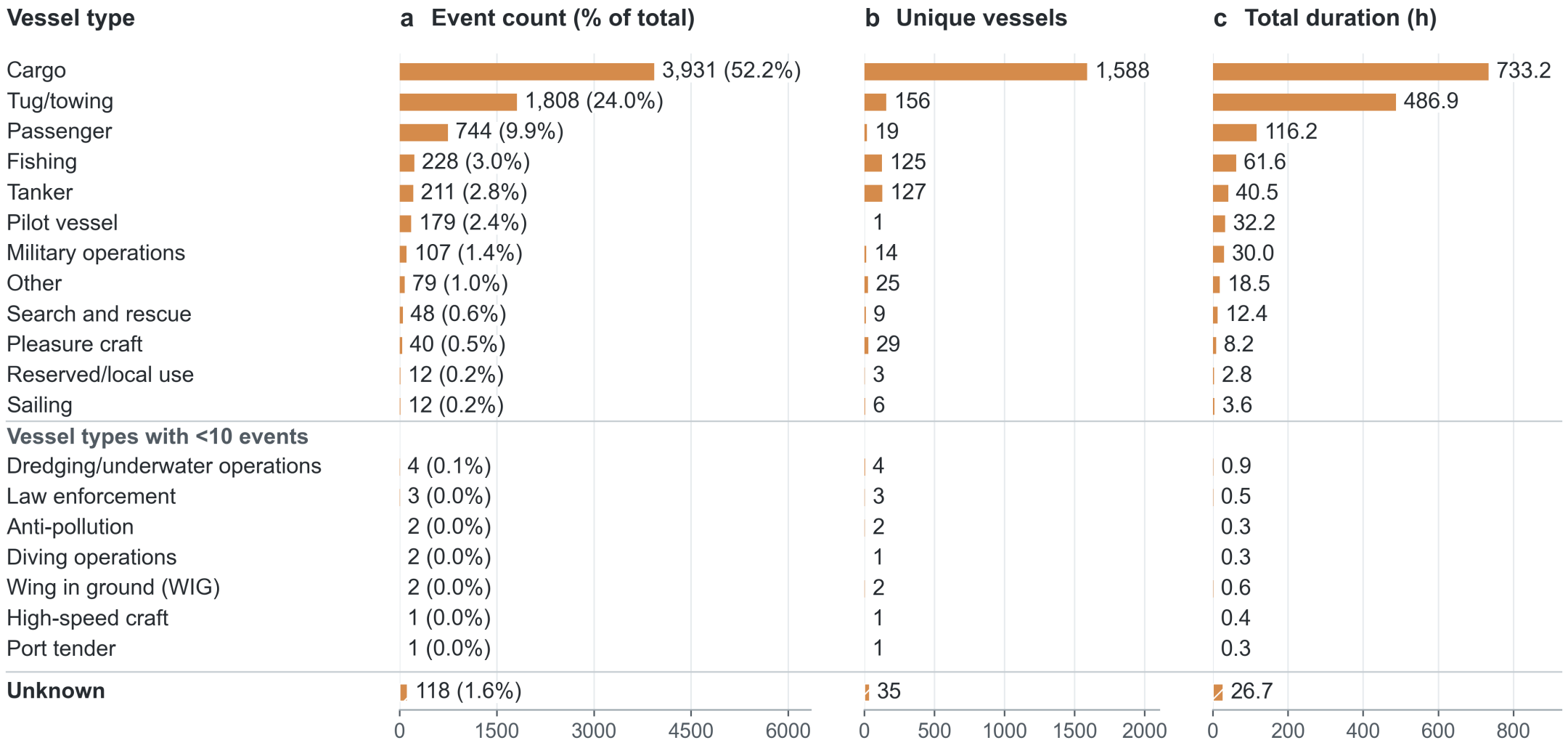

**Figure 7.** Dataset statistics by vessel type at ECHO3.H1 (preliminary). (a) Number and proportion of vessel passage events. (b) Number of unique vessels. (c) Total audio duration.

# 5. Technical Validation

## 5.1. Quality control outcomes

The initial extraction yielded 9,308 candidate vessel passage events across SCVIP and ECHO3.H1. The current total audio duration is approximately 2,023 h (quality control pending at ECHO3.H1). Table 3 summarizes the numbers of candidate and retained events, retention rates, and event duration statistics for each site.

| Site | Candidate events | Retained events | Retention rate (%) | Median duration [IQR] (min) | Total audio duration (h) |
| --- | --- | --- | --- | --- | --- |
| SCVIP | 1,776 | 1,227 | 69.1 | 20.2 [14.6–28.1] | 447 |
| ECHO3.H1 | 7,532 | Pending | Pending | 11.3 [9.6–14.3] | 1,576 |

**Table 3.** Event retention and audio duration statistics (quality control pending at ECHO3.H1).

The primary reason for event exclusion was the difficulty in distinguishing the acoustic response of the target vessel from interfering signals. When two or more vessels reached CPA at similar times, their acoustic signals overlapped, making it difficult to isolate the target response in recordings from a single hydrophone. In other cases, acoustic signals from more distant but stronger sources masked the target response, obscuring its acoustic features and preventing reliable identification of event boundaries. All events retained after quality control meet the same inclusion criteria, with a clearly identified target vessel track, a concurrent acoustic recording, and manually confirmed event boundaries. Provenance records link each event to its source AIS records and original acoustic recordings, supporting data verification and reproducibility.

## 5.2. Temporal consistency

Temporal correspondence between AIS and hydrophone records was assessed by comparing the AIS-derived CPA time with the band-power peak times. For each event, the one-sided power spectral density was calculated from 1 s frames with 50% overlap after mean removal and Hann windowing. Band-power levels were obtained by integrating the power spectral density on a linear scale over four frequency bands (50–150, 150–300, 300–500, and 50–500 Hz) and converting the resulting power values to dBFS. For each frequency band, frame-level band-power levels were aggregated into non-overlapping 10 s bins using the median of valid values. At both sites, the bin with the highest band-power level within ±180 s of the CPA time was identified without additional temporal smoothing. Where recording coverage was incomplete, the peak search was restricted to bins containing valid data. The time offset ($\Delta t$) between the identified band-power peak and the CPA time was then calculated for each frequency band.

At both sites, acoustic peaks generally occurred close to the CPA time (Figs. 8 and 9). For the 50–150, 150–300, 300–500, and 50–500 Hz bands, the median $\Delta t$ values were +16.3, +20.8, +8.3, and +15.1 s at SCVIP and +10.9, −0.6, +3.6, and +8.6 s at ECHO3.H1, respectively. Variations in peak timing among events and frequency bands may reflect differences in vessel operating conditions, acoustic radiation characteristics, and underwater sound propagation. Although the horizontal vessel-to-hydrophone distance is smallest at CPA, received acoustic power also depends on propulsion state, source directivity, and the propagation environment. Measurements of underwater radiated noise from vessels have shown that received levels vary with observation angle and vessel operating state[40,41]. Propagation processes, including surface and seabed reflections, can further influence received levels as a function of distance and frequency[42]. The concentration of acoustic peaks around the CPA time across both sites and all four frequency bands indicates broad temporal agreement between the acoustic recordings and AIS-derived vessel motion, supporting the reliability of their event-level association.

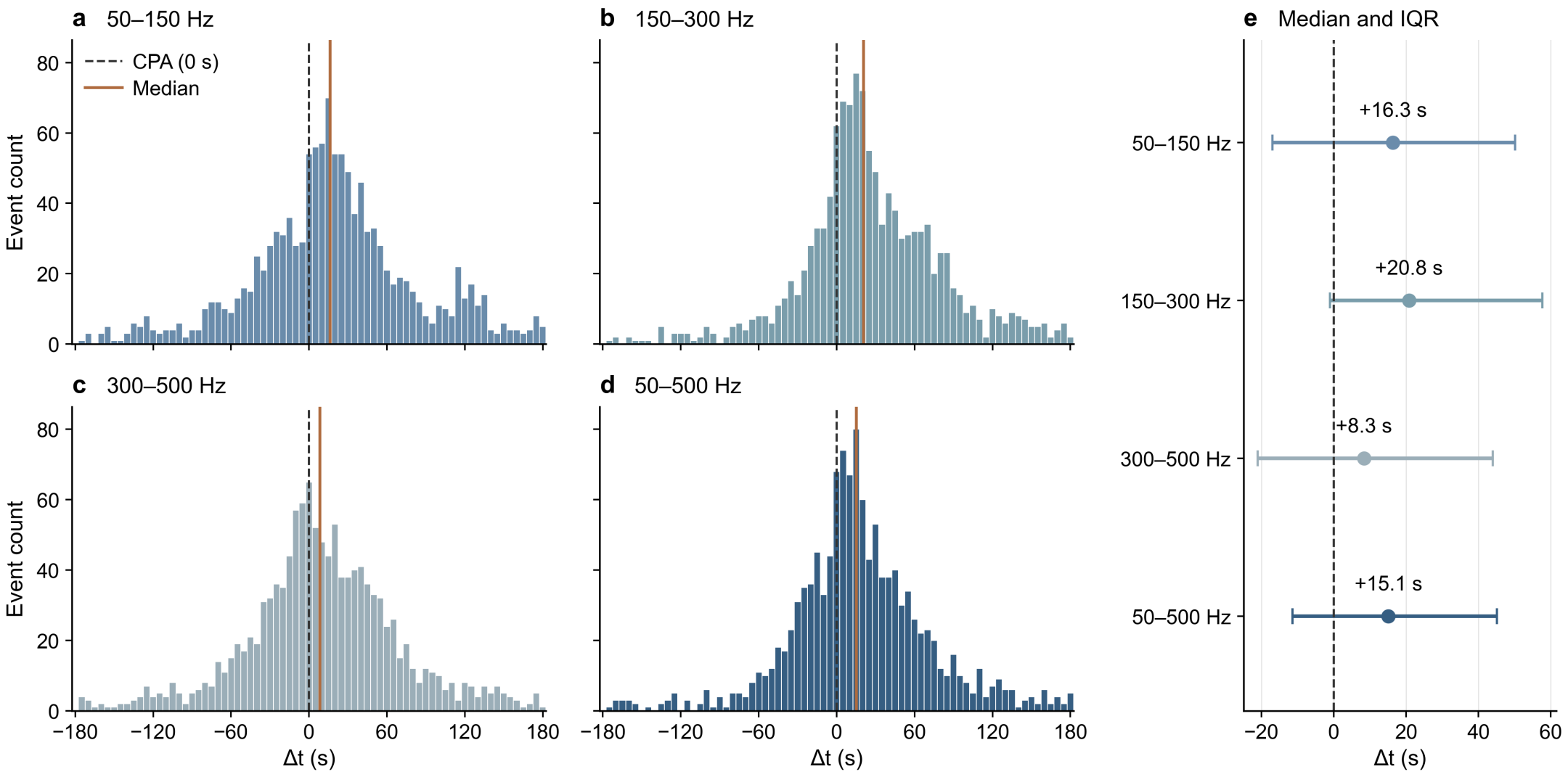

**Figure 8.** Acoustic peak timing relative to the AIS-derived CPA at SCVIP. (a–d) Distributions of time offsets ($\Delta t$) for the 50–150, 150–300, 300–500, and 50–500 Hz bands, respectively. (e) Median offsets and interquartile intervals for the four frequency bands.

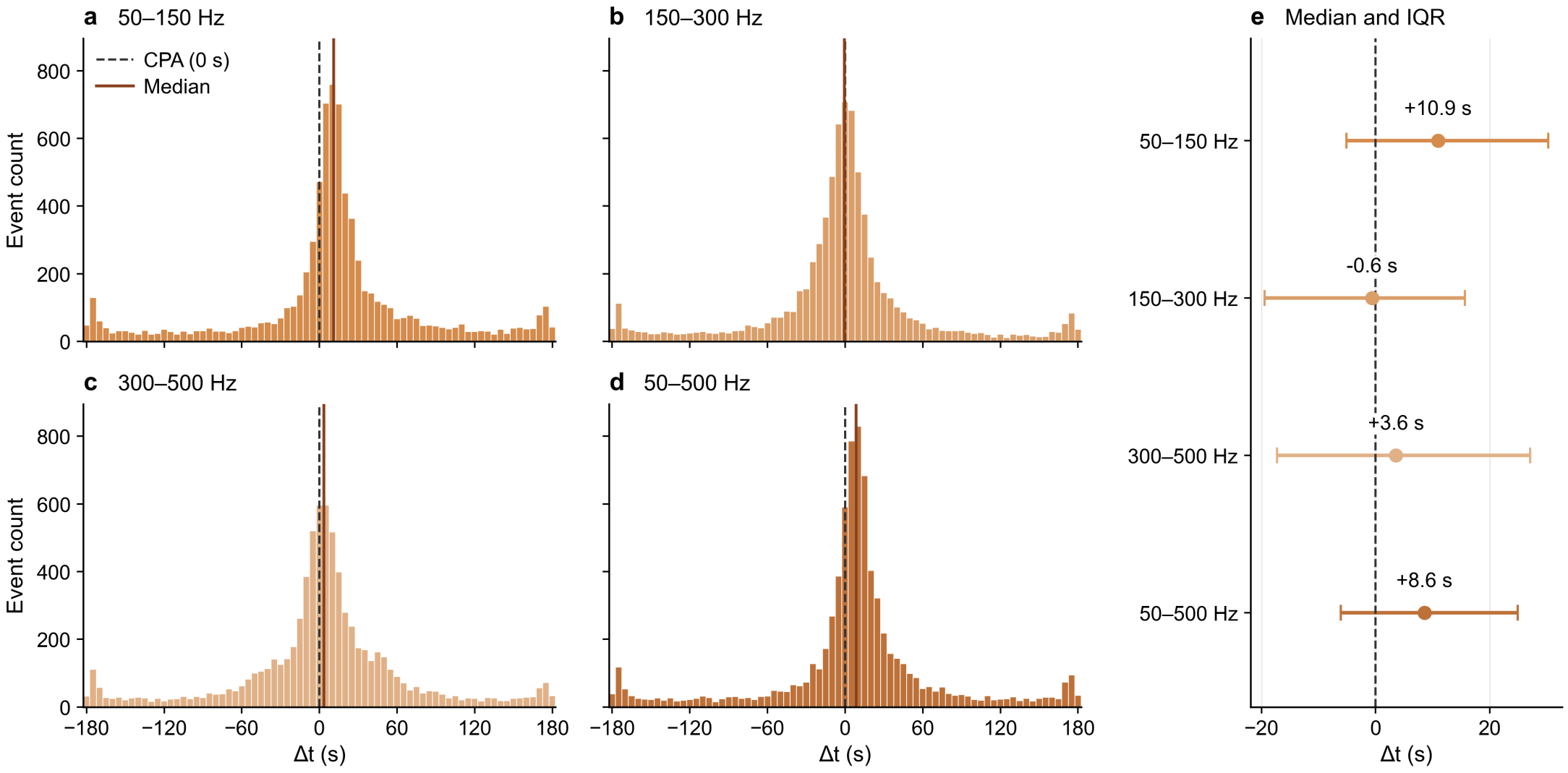

**Figure 9.** Acoustic peak timing relative to the AIS-derived CPA at ECHO3.H1 (preliminary). (a–d) Time-offset distributions for the 50–150, 150–300, 300–500, and 50–500 Hz bands, respectively. (e) Median offsets and interquartile ranges for the four frequency bands.

## 5.3. Acoustic consistency

The relationship between received band-power levels and vessel motion was further examined throughout the passage. Band-power time series for the four frequency bands were calculated as described in Section 5.2 and aligned to the CPA time of each event. At each time relative to CPA, the median band-power level across events was calculated. The distribution of peak band-power levels near CPA was also examined. At both sites, the median curves exhibited a single dominant peak in all four frequency bands (Figs. 10 and 11). Median band-power levels increased as vessels approached the hydrophone, peaked near CPA, and gradually decreased as vessels moved away. Despite variations among individual events in peak level, peak width, and the rates of increase and decrease, this general pattern was consistent across both sites and all frequency bands.

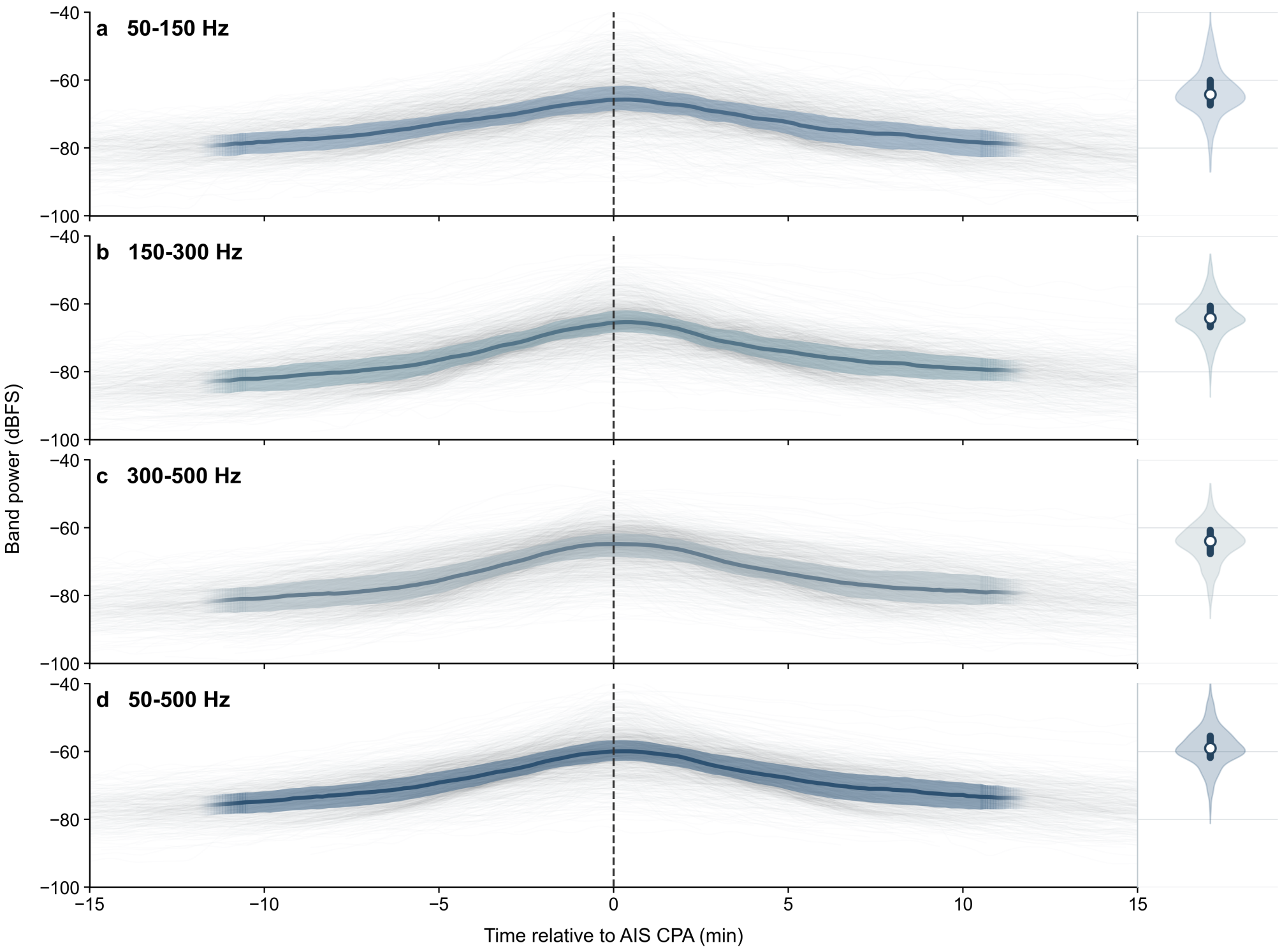

**Figure 10.** Band-power variations relative to the AIS-derived CPA at SCVIP. (a–d) Time series for the 50–150, 150–300, 300–500, and 50–500 Hz bands, respectively. Thin lines represent smoothed time series for individual events. Thick lines and shaded areas indicate the median and interquartile interval at each time. Violin plots show the distributions of peak band-power levels near CPA, with dots and vertical bars indicating medians and interquartile intervals.

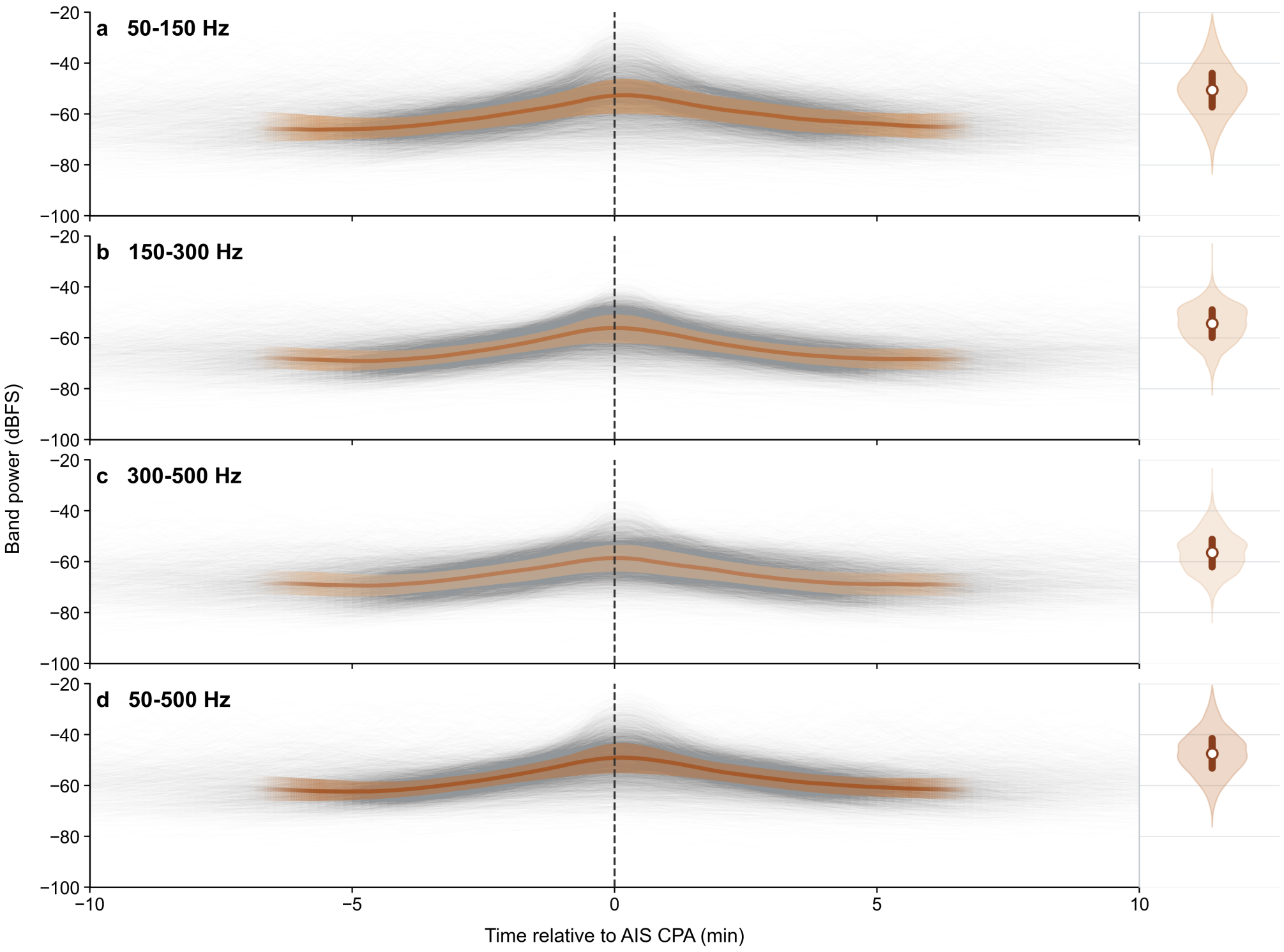

**Figure 11.** Band-power variations relative to the AIS-derived CPA at ECHO3.H1 (preliminary). (a–d) Time series for the 50–150, 150–300, 300–500, and 50–500 Hz bands, respectively. Thin lines represent smoothed time series for individual events. Thick lines and shaded areas indicate the median and interquartile interval at each time. Violin plots show the distributions of peak band-power levels near CPA, with dots and vertical bars indicating medians and interquartile intervals.

The distributions of peak band-power levels near CPA also characterize event-to-event variability in received acoustic signals. In the 50–500 Hz band, the median peak level and interquartile interval were −59.0 dBFS and [−61.8, −55.4] dBFS at SCVIP and −47.4 dBFS and [−53.1, −41.6] dBFS at ECHO3.H1. Differences among events may reflect vessel dimensions, CPA distance, speed, propulsion state, and underwater sound propagation conditions[43,44]. At both sites, the median band-power levels followed the expected progression of a vessel passage. This correspondence between the acoustic response and AIS-derived vessel motion further supports the event-level match between the tracks and recordings.

## 6. Usage Notes

Users can access the dataset through the event index (metadata/events.csv) and filter events by site, vessel type, time range, and CPA distance using the site_id, ship_type, cpa_utc, and cpa_distance_km fields, respectively. Each vessel passage is uniquely identified by its event_id, which can be used to locate the corresponding data files under events/<SITE>/<EVENT_ID>/. The associated quicklooks, available under quicklooks/, provide an overview of the vessel track, recording interval, and main acoustic features. The released audio was prepared by concatenating the original hydrophone recordings in chronological order, trimming them to the event interval, and encoding them in lossless FLAC format. The audio retains the original digital waveform without background subtraction, source separation, or other signal enhancement, allowing users to select analysis windows and signal processing methods suited to their research objectives.

Quality control retained vessel passages with a clearly identifiable acoustic response from the target vessel and reliable event boundaries. Candidate events were excluded when overlapping signals from multiple vessels obscured the target response. The concentration of acoustic peaks around the CPA time, together with systematic variations in band-power levels during vessel approach and departure, supports the event-level association between acoustic recordings and vessel tracks. Retained recordings may nevertheless contain natural ambient sounds, noise from distant vessels, and signals from other unidentified sources[45]. Vessel type labels (ship_type) are derived from AIS records and have not been independently verified against the acoustic recordings. Independent label verification and systematic benchmarking of machine learning methods for acoustic vessel classification remain topics for future research.

## Data availability

A preview subset of MovingShip is publicly available on Zenodo at https://doi.org/10.5281/zenodo.24652482. The complete dataset will be made publicly available upon publication of the peer-reviewed article. The source underwater acoustic recordings and AIS records are available through the Ocean Networks Canada (ONC) Oceans 3.0 data platform (https://data.oceannetworks.ca/).

## Code availability

The Python code used to construct the dataset and the MovingShip quality control software will be made publicly available upon publication of the peer-reviewed article.

## Acknowledgements

The authors would like to thank Ocean Networks Canada (ONC) for providing open access to the underwater acoustic recordings and AIS data used to construct this dataset.

## Author contributions

C.L.: Methodology, Software, Data curation, Validation, Formal analysis, Visualization, Writing – original draft. S.M.: Conceptualization, Methodology, Data curation, Validation, Writing – review & editing. Q.L.: Supervision, Methodology, Data curation, Funding acquisition, Writing – review & editing. L.Z.: Supervision, Methodology, Data curation, Writing – review & editing. Q.Z.: Validation, Visualization, Writing – review & editing. All authors reviewed and approved the final manuscript.

## Funding

This work was supported by the International Influence Seed Fund of the National University of Defense Technology (Grant No. IISF-B26003).

## Competing interests

The authors declare no competing interests.